\documentclass{article}
\usepackage[T1]{fontenc} 
\usepackage[utf8]{inputenc} 
\usepackage[lbd,submission]{ismir}
\usepackage{amsmath,cite,url}
\usepackage{graphicx}
\usepackage{color}
\usepackage{booktabs}

\nolinenumbers

\title{Modeling What's Fake, Not What's Real: One-Class AI Music Detection}

\multauthor
{
Jethro Rongyue Lee$^1$$^*$ \hspace{1cm}
Jeffrey Gordon$^2$$^*$ \hspace{1cm}
George Buck$^3$ \hspace{1cm}
Cedric Lam$^4$
}
{
$^1$ Music and Audio Research Lab, New York University, USA\\
$^{2,3,4}$ Center for Data Science, New York University, USA\\
{\small $^*$Equal Contribution} \\
{\tt\small \{jnl9728, jg5837, gb3112, tvl9586\}@nyu.edu}
}

\def\authorname{J. Lee, J. Gordon, G. Buck, and C. Lam}

\begin{document}

\maketitle
\begin{abstract}
AI-generated music (AIGM) is flooding streaming platforms, necessitating reliable detection for tagging and moderation. Existing likelihood-based detectors model the distribution of real music and flag deviations from it; we ask whether the inverse is equally viable—modeling the distribution of generated music directly. Building on the normalizing-flow framework of MusicDET, we compare three distribution-modeling directions—real-only, fake-only (our inversion), and class-conditional—to a discriminative transformer baseline (SpecTTTra). Our central result is that modeling the fake distribution is a viable in-distribution strategy on SONICS: a one-class flow trained only on AI music attains 0.71\% EER and a 0.14\% false-positive rate at 95\% recall, competitive with the class-conditional (0.23\% EER) and discriminative (0.55\% EER) models. Importantly, our fake-only modeling approach requires no density estimate of real music and, unlike real-only modeling, produces scores that actually separate real from AI music. We additionally quantify false-positive rates—rarely reported in prior work—document reproducibility limitations, and show that no modeling direction transfers to unseen generators, exposing a three-way trade-off between in-distribution accuracy, cross-generator generalization, and low FPR.
\end{abstract}
\section{Introduction}\label{sec:introduction}
Music fans hold concerns about the artistic integrity of creative AI projects and dishonesty about the use of AI by creators \cite{shank2023ai}. Many also worry that AI music tools displace human artists and exploit existing intellectual property \cite{arts8030115}. Music streaming platforms may also seek to prevent low-quality AI music from crowding their platforms \cite{arts8030115}. To address these concerns, researchers and industry practitioners have explored tools for AI detection in music ~\cite{rahman2025sonics,10890655,li2024audio,
oh2026artifactnetdetectingaigeneratedmusic,11249059}.

Prior work in AI music detection has focused largely on detecting the artifacts left behind by AI music generators \cite{10890655, oh2026artifactnetdetectingaigeneratedmusic, afchar2025fourierexplanationaimusicartifacts, rigaud2026detectionaigeneratedstemshybrid}. Building on this spectral approach, MusicDET’s zero-shot approach \cite{han2026musicdetzeroshotaigeneratedmusic} estimates the distribution of time--frequency spectral-energy features from real audio, treating low-likelihood samples as AI-generated. Similarly, Batra et al. \cite{batra2025melodymachinedetectingsynthetic} proposed CLAM, which learns the coherence of real audio and determines whether an input conforms to human music's structure or exhibits machine-induced disruptions. However, we question the need to model real music's distribution for better detection. We thus invert the logic of \cite{han2026musicdetzeroshotaigeneratedmusic} and \cite{batra2025melodymachinedetectingsynthetic} by modeling the \emph{AI}-music distribution, where high likelihood under this distribution suggests AI generation. This method is further motivated by how generators can produce samples rapidly for training and that real music may be more heterogeneous and thus harder to model with a concentrated density \cite{han2026musicdetzeroshotaigeneratedmusic, li2026m6}.

Moreover, a false positive in AI music detection may mean falsely accusing a
real artist of using AI, or in the worst case, blocking or demonetizing their
music.\footnote{iMusician, ``AI False Positives in Music: What Artists Need to
Know,'' \url{https://imusician.pro/en/resources/blog/ai-false-positives-in-music}
(accessed Sep.\ 20, 2026).} Models reporting near-perfect F1 or accuracy can also encounter massive false-positive spikes when evaluated under unified real-world protocols \cite{oh2026artifactnetdetectingaigeneratedmusic}. Yet, previous AI music detection papers using the distribution approach do not report any false positive rates (FPR) \cite{han2026musicdetzeroshotaigeneratedmusic, batra2025melodymachinedetectingsynthetic}. Thus, to our knowledge, we provide the first systematic FPR comparison across distribution-modeling directions.

\section{Method}\label{sec:method}
Following \cite{han2026musicdetzeroshotaigeneratedmusic}, we train three normalizing flows \cite{9089305} on log-STFT spectral-energy features. Model A estimates \(p(x\mid\mathrm{real})\) (low-likelihood = AI). Model B, our inversion, estimates \(p(x\mid\mathrm{AI})\) (high-likelihood = AI). The class-conditional model (CC) maps both classes to distinct prior modes. All use MusicDET's architecture. SpecTTTra acts as a discriminative baseline \cite{rahman2025sonics}. All models are trained and evaluated in-distribution on Suno\footnote{\url{https://suno.com/l/ai-music-app}} and Udio\footnote{\url{https://www.udio.com/}} music from the SONICS dataset \cite{rahman2025sonics}.

We then assess out-of-distribution (OOD) generalization. We score the SONICS-trained models directly on samples in FakeMusicCaps \cite{comanducci2025fakemusiccaps} from five generators—MusicGen \cite{NEURIPS2023_94b472a1}, MusicLDM \cite{10447265}, AudioLDM2 \cite{10530074}, Stable Audio \cite{10888461}, and Mustango \cite{melechovsky-etal-2024-mustango}. Moreover, the real reference audio the SONICS-trained models were trained on differs from those in FakeMusicCaps. For real audio, we scraped the source videos of both datasets, recovering 86.2\% of the SONICS reals and 95.3\% of the FakeMusicCaps reals. We used each dataset's official train-validation-test splits. Following \cite{han2026musicdetzeroshotaigeneratedmusic}, we sampled all tracks at 16 kHz with random crops of 4-second segments.

\section{Results}\label{sec:results}

\newcommand{\ci}[3]{\shortstack{#1\\{\tiny[#2,\,#3]}}}
\begin{table}[t]
  \centering
  \footnotesize
  \setlength{\tabcolsep}{4pt}
  \resizebox{\columnwidth}{!}{%
  \begin{tabular}{lcccc}
    \toprule
    Method & EER (\%) & FPR$_{@95}$ (\%) & Rec.$_{@95}$ & Prec.$_{@95}$ \\
    \midrule
    Class-cond.\ (repro) \cite{han2026musicdetzeroshotaigeneratedmusic}    & 0.23  & \ci{0.00}{0.00}{0.04}  & 0.945 & 1.000 \\
    SpecTTTra \cite{rahman2025sonics}              & 0.55  & \ci{0.01}{0.00}{0.06}  & 0.959 & 1.000 \\
    \textbf{Model B (ours)} & 0.71 & \ci{0.14}{0.08}{0.24} & 0.951 & 0.999 \\
    Model A \cite{han2026musicdetzeroshotaigeneratedmusic} & 27.99 & \ci{64.60}{63.65}{65.53} & 0.951 & 0.655 \\
    \bottomrule
  \end{tabular}%
  }
  \caption{\textbf{In-distribution.} Train and test on SONICS \cite{rahman2025sonics} (i.e., Suno chirp-v3.5 $+$ Udio udio-120s).
  Score threshold is \emph{fixed on validation set} to
  yield 95\% recall, then applied unchanged to test set; the Rec.$_{@95}$
  column reports the resulting \emph{test} recall, so
  the numbers describe held-out test performance at a validation-selected operating point rather than a retrospective
  test-ROC operating point. FPR = fraction of \emph{real} songs flagged as
  AI, with a Wilson 95\% CI ($n{=}9{,}900$ real clips). EER is
  threshold-independent.}
  \label{tab:sonics}
\end{table}

\begin{table}[!t]
  \centering
  \footnotesize
  \setlength{\tabcolsep}{4pt}
  \begin{tabular}{lcccc}
    \toprule
    Recall (\%) & \shortstack{{A}\\ {(real)}} & \shortstack{\textbf{B}\\(fake)} & \shortstack{CC\\(both)} & \shortstack{Spec\\(disc.)} \\
    \midrule
    MusicGen \cite{NEURIPS2023_94b472a1}     & {76.5} & 3.1  & 0.0 & 0.0 \\
    MusicLDM \cite{10447265}     & {64.4} & 8.0  & 0.0 & 0.4 \\
    AudioLDM2 \cite{10530074}    & {72.2} & 0.7  & 0.0 & 0.0 \\
    Stable Audio \cite{10888461} & {80.4} & 1.1  & 0.0 & 0.2 \\
    Mustango \cite{melechovsky-etal-2024-mustango}     & {71.5} & 9.3  & 0.0 & 36.9 \\
    \midrule
    FPR (\%) & {71.6} & 3.4 & 0.6 & 0.2 \\
    EER (\%) & {49.7} & 44.6 & 55.1 & 41.7 \\
    \bottomrule
  \end{tabular}
  \caption{\textbf{Out-of-distribution.} Recall retained at the validation-selected threshold.
  Each model uses the threshold fixed on the SONICS validation set for 95\%
  recall in-distribution (as in Table~\ref{tab:sonics}); we report the recall
  (\%) that survives on each \emph{unseen} generator from FakeMusicCaps \cite{comanducci2025fakemusiccaps}, plus each model's FPR (\%)
  on FakeMusicCaps reals and its threshold-independent EER (\%, averaged over the five generators). Recall collapses for the fake (B), joint (CC), and
  discriminative (Spec) detectors, while Model A
  retains recall only by flagging most audio (72\% FPR). EER near chance for
  every method confirms the low FPRs of CC and Spec reflect near-zero
  recall, not accurate detection.}
  \label{tab:fmc}
\end{table}

Modeling the AI distribution yields a detector competitive with the class-conditional MusicDET approach and SpecTTTra with only single-class supervision (Table~\ref{tab:sonics}). Here, we did not reproduce the results of MusicDET's distribution-of-real detector, so reconciling our results with the low zero-shot EER reported by~\cite{han2026musicdetzeroshotaigeneratedmusic} is future work.

Meanwhile, recall on unseen generators collapses (Table~\ref{tab:fmc}). The fake, joint, and discriminative detectors classify almost all OOD audio as real—recall is 0.7--9.3\% for Model B and near 0\% for the class-conditional and discriminative models (except 37\% for SpecTTTra on Mustango)—while the real-distribution model retains recall only by over-flagging, at 72\% FPR. Model B's collapse shows the downside of its in-distribution strength: by tightly modeling the Suno/Udio distribution, it assigns low likelihood to fakes from unseen generators, so they fall outside its learned distribution and are labeled real.

\begin{figure}[t]
  \centering
  \includegraphics[width=\columnwidth]{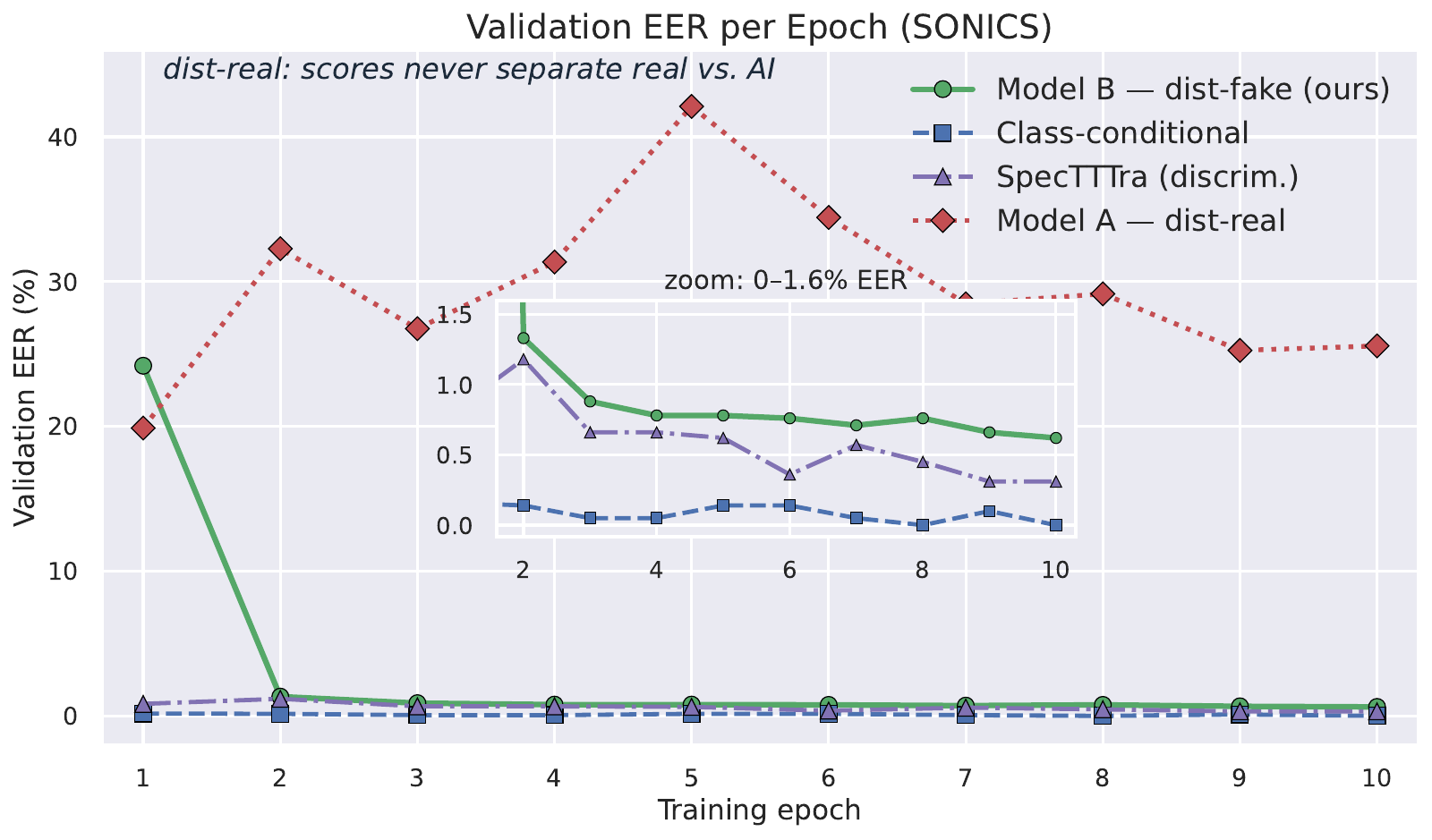}
  \caption{Validation EER per epoch on SONICS. The distribution-of-fake (ours), class-conditional, and discriminative models separate real from AI (EER <1\%) by epoch 3; the distribution-of-real flow converges in likelihood, but its scores never separate the two (EER 20–42\%).}
  \label{fig:convergence}
\end{figure}

Notably, during training, the distribution-of-fake flow's likelihood separates real from AI music within two epochs (validation EER falling from 24.2\% at epoch 1 to 1.3\% at epoch 2 and 0.62\% by epoch 10), and the class-conditional and discriminative models perform similarly (Figure~\ref{fig:convergence}). The distribution-of-real flow, in contrast, \emph{converges only in likelihood}. Its validation NLL plateaus by epoch 6, yet its scores never separate the two classes, with validation EER oscillating between 20\% and 42\%. Neither fourfold greater flow depth nor twice as many training epochs improved separation. We postulate that this discriminability issue results from the diversity of human music, causing a density fit to real music to treat AI music roughly as likely as real music. Conversely, the AI-music distribution is tighter, so it assigns genuine AI clips distinctly higher likelihood, leaving real music as the clear outlier \cite{han2026musicdetzeroshotaigeneratedmusic, li2026m6}.

\section{Conclusion}

Modeling the fake distribution is a viable, low-FPR, one-class approach that converges in likelihood, separates real from AI, and needs no model of real music. However, no method resolves the three-way trade-off across in-distribution accuracy, cross-generator generalization, and low FPR: the same tight fit that yields a low in-distribution FPR is what fails to cover unseen generators. We would like to explore modeling the distribution from samples from \emph{many} generators, as we believe that this can lead to a single robust detector that successfully detects AI music from a wide range of sources.

\section{AI Usage Statement}

Claude Opus 4.8 assisted with pipeline debugging and manuscript editing. The authors designed the experiments, verified all results and claims, and take full responsibility for the paper.

\bibliography{ISMIRtemplate}

\end{document}